# Detection of Threading Dislocations at the surface of crystalline Ge via Spatially Selective Low-Voltage SEM-REELS

Ritik Tanwar[1], Abbas Kosari Mehr[1], Afonso De Cerdeira Oliveira[2], Erfan Afshar[1], Giovanni Isella[2], Silvia Maria Pietralunga[3], Alberto Tagliaferri[1]

[1] *Dipartimento di Fisica, Politecnico di Milano, piazza Leonardo da Vinci, 32, I-20133 Milano, Italy*

[2] *LNESS-Dipartimento di Fisica, Politecnico di Milano, via F. Anzani, 42, I-22100 Como, Italy*

[3] *CNR-Istituto di Fotonica e Nanotecnologie, piazza Leonardo da Vinci, 32, 20133 Milano, Italy*

## Abstract

We report the first application of Low-Voltage Reflection Electron Energy-Loss Spectroscopy (LV-REELS; <400 eV) for spatially selective, surface-sensitive analysis of threading dislocations in epitaxial Ge on Si using an Ultra-High-Vacuum (UHV) Scanning Electron Microscope (SEM). Threading dislocations modify the LV-REELS spectrum by increasing the backscattering yield and scattering probabilities, mainly for elastic scattering and bulk valence-plasmon losses (~17 eV) in Ge. A further, potentially dislocation-related spectral feature is observed in the 7–12 eV energy-loss region. We attribute the observed intensity and scattering probability contrast to dislocation-induced changes in electron channelling. Possible interpretations of the changes in plasmon-loss behaviour and the spectral features in the 7–12 eV range are discussed. These findings establish an experimental foundation for developing LV-REELS as a surface-sensitive technique for defect characterisation in crystalline semiconductors, with the possibility of non-destructive, *in operando* electric actuation. The results also motivate further theoretical investigation of defect-related spectral contrast and its potential for defect mapping in semiconductors.

## 1. Introduction

Scanning Electron Microscopy (SEM) is widely used to reveal nanoscale surface topography through secondary-electron (SE) detection. Despite its high-resolution imaging and simple sample preparation, its broader analytical potential remains underexploited. Modern materials characterisation can benefit from SEM multimodal capabilities, including Backscattered Electron (BSE) imaging, Energy Dispersive X-ray Spectroscopy (EDX), Cathodoluminescence (CL), and Auger Electron Spectroscopy (AES), providing complementary information on material properties at the micro- and nanoscale **[1]**. To identify and analyse defects in semiconductors, other SEM-based techniques, such as Electron Channelling Contrast Imaging (ECCI) **[2,3]**, Electron Beam Induced Current (EBIC) **[4]**, and Cathodoluminescence (CL) **[5]**, can provide information regarding structural, electrical, and optical defect properties. However, these methods mainly probe bulk properties and lack sufficient surface sensitivity. As device architectures become increasingly complex and shrink to nanometric dimensions, especially with the integration of 2D materials, local and surface-specific defect analysis is becoming increasingly urgent **[6]**.

A key challenge, therefore, is to combine surface sensitivity with spatially localised investigation, for which SEM provides a suitable platform. A spectroscopic approach based on BSE detection can address this need of pressing importance. Reflection-Electron-Energy-Loss Spectroscopy (REELS) has already been applied to investigate defect states in dielectrics and estimate bandgaps in wide-bandgap materials **[7,8]**.

Reported REELS **[7–9]** analyses rely on Primary Electron (PE) beams at high energies (> 500 eV), which therefore heavily convolve surface and bulk information **[10]**. Moreover, dedicated spectroscopic systems generally lack the spatial resolution required for nanoscale electronic devices, and integrating electron energy spectroscopy directly into the SEM framework has been overlooked. Recent advances in electron optics and detection instrumentation have renewed interest in integrating spectrometers within SEM **[9,11]**. REELS is particularly attractive because it is non-destructive and requires minimal sample preparation. Implementing spatially selective REELS in SEM could therefore provide a powerful approach for surface-defect analysis in semiconductors. Here, we demonstrate for the first time Low-Voltage REELS (<400 eV, LV-REELS) integrated into an SEM platform for analysing surface defects in Germanium (Ge) epitaxial films grown on Silicon Si(001). The investigated defects are threading dislocations generated by the ~4.2% lattice mismatch between Ge and Si, which extend to the Ge film surface **[12,13]**. Electron-Energy-Loss Spectroscopy (EELS) studies in Transmission-Electron Microscopy (TEM) have already detected electron energy-loss spectral features associated with dislocations, locally confined to the dislocation core and its vicinity, in metals **[14]**. More recently, the localised phonons of individual dislocations at a Si/Ge interface have been analysed via monochromated EELS in a Scanning TEM (STEM) **[15]**. Using LV-REELS, we identify distinct spectral signatures associated with dislocations in Ge epitaxial films, including enhanced elastic backscattering, increased bulk plasmon losses, and potentially characteristic interband transitions that may serve as dislocation fingerprints. The finding opens new possibilities for non-destructive, fundamental, and high-throughput surface-defect analysis within SEM platforms.

# 2. Method

We performed LV-REELS in a PHI 660 Scanning Auger Microscope (SAM), featuring a Schottky field-emission gun and an electron-column coaxial Cylindrical Mirror Analyser (CMA) with a constant relative energy resolution of $\Delta E/E = 0.6\%$, under an ultra-high vacuum (UHV) regime at a base pressure $< 1.5 \times 10^{-9}$ Torr. Figure 1a schematically illustrates the experimental setup. We used three PE landing kinetic energies: $E_{PE}$ = 190 eV, $E_{PE}$ = 325 eV, and $E_{PE}$ = 1002 eV, at a beam current of ~1.4 nA. LV-REELS spectra were acquired with effective lateral sampling dimensions of 55 μm × 30 μm, 38 μm × 26 μm, and 23 μm × 18 μm at PE energies of 190, 325, and 1002 eV, respectively. Two material samples: (a) a Ge single crystal (SC) with (001) orientation, hereafter referred to as the “Ge-ref.”, and (b) a 1.5 μm-thick Ge epilayer, epitaxially grown on Si(001) substrates by low-energy plasma-enhanced chemical vapour deposition (LEPECVD) resulting in a complete structural relaxation **[13]**. Cyclic thermal annealing reduced the threading dislocation density (TDD) in the Ge epilayer to $9 \times 10^{6}$ $cm^{-2}$, as evidenced by surface etch pit counting **[16]**; the resulting RMS surface roughness was < 1nm and consistent with previously reported values **[13,17]**. This sample is hereafter referred to as the “Ge-disl.” Before loading into the microscope chamber, samples were treated ex situ to remove the native oxide layer from the surface. This was achieved by etching the samples in a 5% hydrofluoric (HF) acid solution (3 × 45 seconds), rinsing in de-ionised water, and drying under nitrogen ($N_2$) flow, then transferring them to the SAM’s High Vacuum (HV) load-lock chamber within 2 minutes to prevent reoxidation. Elemental compositional analysis at the surface of both samples was performed by Auger Electron Spectro-microscopy (AES), by measuring the Auger emission lines of Germanium (LMM~1157 eV; MVV~53 eV), Carbon (KLL~272 eV), Oxygen (KLL~510 eV), and Silicon (LMM~96 eV; KLL~1621 eV) **[18]**.

# 3. Results and Discussion

## 3.1 Auger Electron Spectro-microscopy for surface composition

AES measurements were performed at 3 keV PE energy, with a current of ~12 nA and an acquisition time of 11.8 min, over an acquisition area of 23 × 18 μm. The relative atomic ratios of Ge:O:C, derived from AES measurements after element-specific relative sensitivity-factor(RSF) correction, were 1:0.11:0.28 and 1:0.09:0.19 for the Ge-ref and Ge-disl. samples, respectively. The low O/Ge ratios suggest limited native oxide formation ($GeO/GeO_2$) following HF cleaning, while the lower C/Ge ratio for the Ge-disl. layer indicates a reduced relative carbon contribution measured on the surface using AES, as shown in the supplementary section**[S1.1]**.

The carbon detected by AES may primarily originate from electron-beam-induced decomposition of (i) residual hydrocarbons in the microscope chamber and (ii) hydrocarbons already adsorbed onto the sample surface during air exposure following HF cleaning, which may diffuse toward the irradiated region during spectrum acquisition. The relative carbon contribution derived from AES can be regarded as a conservative upper limit for electron-beam-induced carbon contamination during LV-REELS under comparable contamination conditions. The electron dose used during LV-REELS measurements was 1/740 of that used to acquire the AES spectrum, which should substantially limit electron-beam-induced carbon accumulation. Achieving similarly low electron doses in AES is challenging owing to the need for sufficient signal-to-noise ratios within the limited analysis area.

After the AES and LV-REELS acquisitions, the surface layer was $Ar^+$ ion-sputtered *in situ* (0.7 keV for 15 min using an $Ar^+$ion beam current of 170–190 nA and a raster area of $1 \times 1$ $mm^2$), and the surface composition was measured again to identify the depth distribution of the contaminants. The absence of the O signal after sputtering indicates that oxygen is confined at the surface **[S1.2]**. Furthermore, after sputtering and re-exposure to the same electron-beam dose used in the LV-REELS acquisitions in UHV, the C signal is nearly negligible. This suggests that C contamination here comes primarily from adsorbed hydrocarbons during air exposure after HF cleaning, rather than from direct contamination in the microscope chamber **[S1.2]**. Assuming a continuous and homogeneous (C+O) overlayer **[19–21]**, representing the most conservative scenario in terms of Ge signal attenuation for a given amount of surface contamination, the estimated overlayer thickness for Ge-ref. and Ge-disl. samples are 0.45 nm and 0.22 nm, respectively**[S1.2]**.

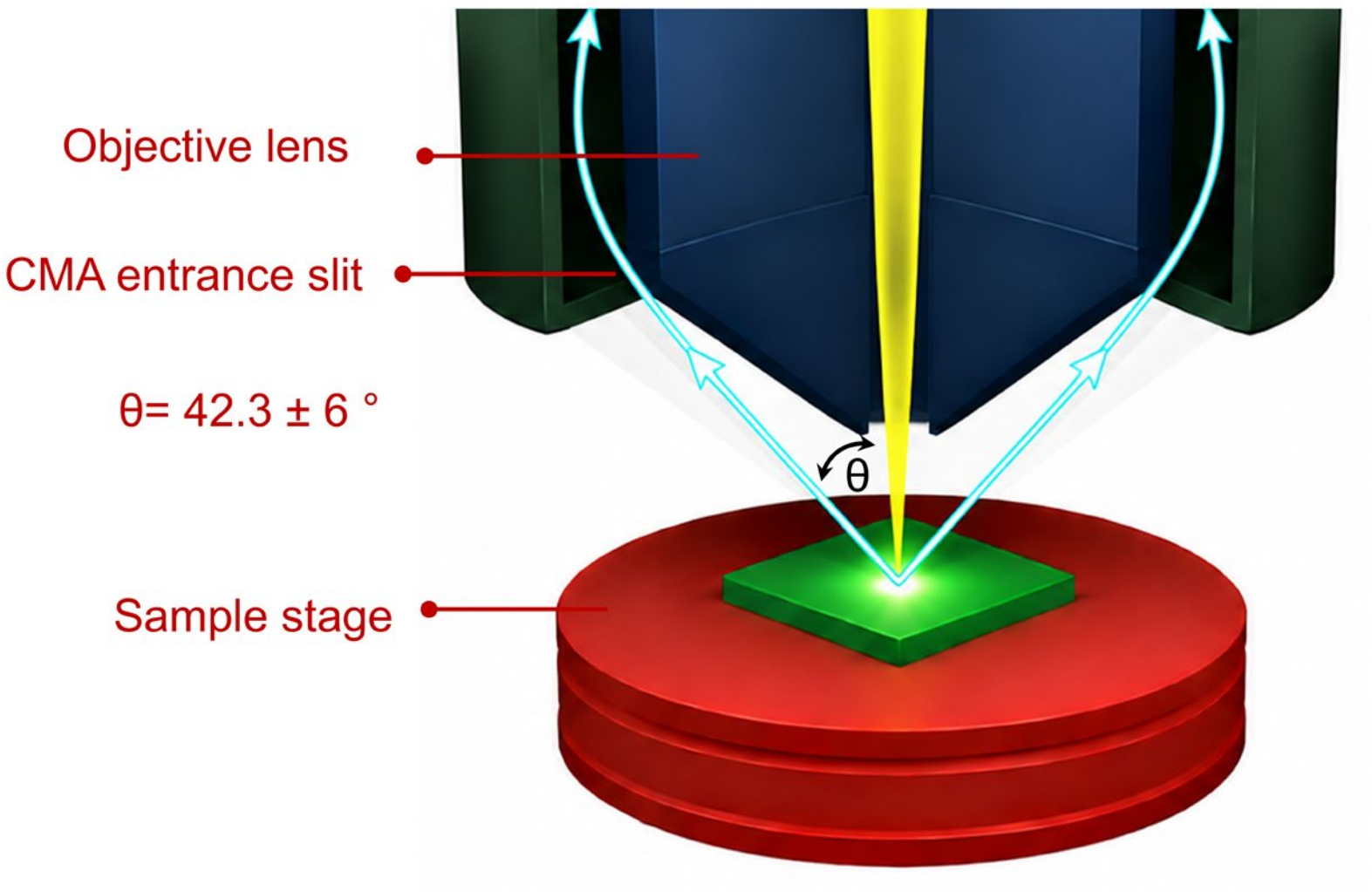

***Figure 1*** *Schematic of the REELS setup within a Scanning Auger Microscope. The primary electron (PE) beam probes the sample at normal incidence, and spectra are acquired by a Cylindrical Mirror Analyser (CMA) at $42.3° \pm 6°$ from the surface normal ($2\pi$ rotational symmetry around the electron beam).*

## 3.2 LV-REELS spectra

Figure 2 presents the LV-REELS spectra obtained for both samples at $E_{PE}$=190eV (Fig. 2a), $E_{PE}$=325 eV (Fig. 2b), and $E_{PE}$=1002 eV (Fig.2c). In each spectrum, the zero-loss peak (ZLP), centred at 0 eV, is dominated by elastically scattered electrons and may include unresolved quasi-elastic contributions, such as phonon scattering. From the Full Width at Half Maximum (FWHM) of the ZLP, the energy resolution of the LV-REELS measurements is ~1.36 eV, ~2.1 eV, and ~6 eV at the three PE energies, respectively. Figure 2d shows the relative standard deviation (RSD, %) of spectra measured over five distinct areas on the sample surface. The good reproducibility of the results is indicated by RSD < 5% across the entire energy-loss spectrum, suggesting that the LV-REELS signal predominantly originates from Ge (001) rather than stochastically distributed surface contaminants (C+O). The energy-loss spectra in panels *a*, *b* and *c* show three main features: a shoulder at ~7–8 eV and two prominent peaks at ~17 and 34 eV. The former can be attributed to BSE that excite an electronic interband transition or a single surface plasmon **[22–27]**, while the latter are attributed to the excitation of single and double bulk plasmon excitation by the same BSE, respectively, arising from collective oscillations of the valence electrons induced by the incident PE beam in Ge **[28–31]**. An additional contribution to the peak at about 34 eV can originate from the direct ionisation of Ge 3*d* electrons, with a binding energy of ~29 eV. However, as shown in Figure 2c, the relative spectral weight of the 30 eV peak increases with PE energies, while the cross-section for the generation of the Ge 3*d* hole decreases **[32]**, supporting attribution to increased multiple-scattering probability and the dominant contribution of two-plasmon generation. The detection of plasmon energy losses from crystalline Ge supports BSE penetration into the Ge volume and indicates that the detected LV-REELS signal predominantly originates from interactions in Ge.

The low PE energies used in LV-REELS limit electron penetration to the near-surface region and enhance surface sensitivity. Electron penetration and backscattering depths were estimated by Monte Carlo (MC) simulations of electron trajectories in solids, using CASINO software **[33,34]**. Estimated electron penetration depths in Ge with the most conservative (C+O) overlayer system are approximately 2.9 nm ($E_{PE}$ = 190 eV), 6.5 nm ($E_{PE}$ = 325 eV), and 27 nm ($E_{PE}$ = 1002 eV). The corresponding maximum backscattering depths are significantly smaller: about 1.4 nm, 3 nm, and 12.5 nm, respectively.

Two further parameters of key importance in REELS are the *transport mean free path* (TMFP) and the *inelastic mean free path* (IMFP). The TMFP defines the length scale over which successive scattering events cumulatively alter the electron’s propagation direction, resulting in a significant change in the net electron transport direction relative to the incident direction. In REELS, this helps estimate the characteristic depth from which electrons can experience large-angle backscattering, particularly due to elastic scattering. Conversely, the IMFP denotes the average distance an electron travels between successive inelastic scattering events and thus helps in estimating the information depth associated with energy-loss features observed in REELS spectra. In Ge, the TMFP values at the three PE energies considered are approximately 1.44 nm, 1.95 nm, and 6.32 nm, while the corresponding IMFP values are approximately 0.69 nm, 0.99 nm, and 2.13 nm, respectively **[19]**. These considerations establish LV-REELS at kinetic energies below 400 eV as a novel tool for investigating surface and shallow buried interfaces in SEM, owing to its accessible surface sensitivity arising from the shallow probed interaction volume.

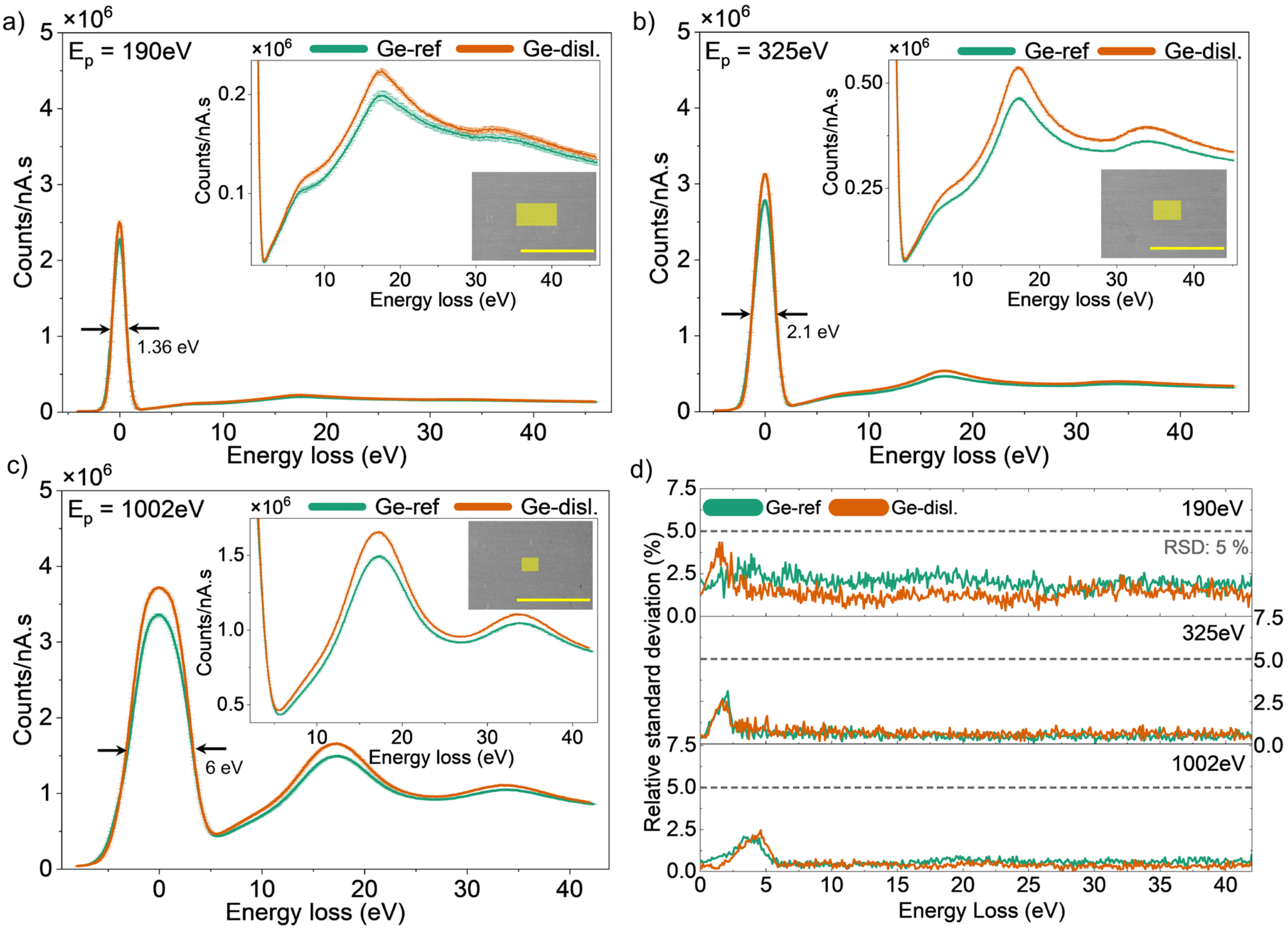

***Figure 2*** *LV-REELS spectra of Ge-ref. and Ge-disl. acquired at primary electron (PE) energies of (**a**) 190 eV and (**b**) 325 eV (**c**) 1002 eV. The sharp peak at 0 eV corresponds to the zero-loss peak (ZLP) of elastically backscattered electrons (BSE), followed by the electron energy-loss spectrum (>0 eV). Insets show the magnified loss spectra. Insets show in situ acquired SEM images in SAM, with the selected areas for spectrum acquisition in both samples. The scale bar is 100 µm; (d) the Relative standard deviation (RSD%) throughout the spectrum.*

### 3.2.1 Intensity variations

When comparing LV-REELS spectra taken at different PE energies on both Ge samples (Figure 2a–c), the first striking observation is the difference in the overall BSE signal, which is higher for the Ge-disl. sample, with mostly pronounced differences occurring in the ZLP and in the low-loss region (<25 eV). Evidently, such a difference cannot be explained by a variation in atomic number (Z) **[35]**. The LV-REELS signal is stronger for the Ge-disl sample, which has lower (C+O) contamination. If the ZLP intensity difference were attributed solely to variations in overlayer thickness (assumed to be continuous), it would be expected to decrease, or at most remain approximately constant, with increasing PE energy. However, for the discontinuous overlayers, the energy dependence would also be governed by the surface coverage and local overlayer thickness. The experimentally observed increase in relative ZL-BSE intensity contrast with increasing PE energy is inconsistent with both continuous-overlayer attenuation and complete blocking by thick contamination islands **[S1.3]**. This therefore supports an intrinsic difference in the elastic scattering properties of the samples rather than variations in surface contamination. This indicates that the intensity difference must have an intrinsically Ge-related origin, and the most plausible hypothesis is that it stems from the presence of dislocations.

A tentative origin of the overall intensity variation is electron channelling in crystalline solids, which becomes particularly relevant to the present study (though totally neglected in CASINO's MC simulations). Upon entering the crystal, the PE beam interacts with the periodic lattice potential, producing a crystal-lattice coherent wavefield described by a superposition of Bloch waves. The orientation of the incident beam relative to the crystal lattice determines the spatial distribution of wavefield intensity at the atomic nuclei and, consequently, the probability of electron backscattering. Elastic and inelastic scattering processes further redistribute the electron wavefield, generating both forward-propagating and backscattered components; the latter contribute to the detected BSE signal.

We tentatively suggest the following mechanism to account for the overall spectral contrast observed in LV-REELS, reflecting the dislocation-induced changes in local electron channelling in the Ge(001) crystal. Under normal-incidence illumination, the electron wavefield in both samples is determined by the relative alignment of the incident beam with the lattice. However, lattice distortions due to dislocations alter the spatial distribution of the electron wavefield, increasing the electron probability density near atomic columns around dislocations and enhancing the probability of backscattering, a phenomenon used in ECCI to give rise to defect contrast in imaging **[1,2]**. LV-REELS captures this dislocation-induced backscattering enhancement as an averaged response over the acquisition area, consistent across each PE energy investigated. The absolute change is most pronounced in the ZLP and low-loss region, where detected electrons largely retain the directional character of the incident wavefield and originate predominantly from relatively shallow depths, resulting in higher backscattering intensity. Conversely, electrons contributing to the high-loss tail (>25 eV) typically undergo multiple scattering events and have effectively travelled deeper into the crystal. As a result, they progressively lose the memory of their initial propagation direction and become less sensitive to local electron-channelling conditions. This reduced sensitivity accounts for the progressive convergence of the spectra towards an asymptotic behaviour in the high-energy-loss region.

### 3.2.2 Dislocations modified electron scattering probabilities

The LV-REELS spectra were normalised to the respective total backscattered intensity integrated over the whole spectral range in Figure 3, so the spectral weight represents the backscattering probability per eV that a BSE undergoes the energy loss associated with a channel with unit energy width. Figure 3(a–c) plots the normalised spectra acquired at different PE energies, with the ZLP and energy-loss regions shown separately. In all cases, both elastic and inelastic scattering contributions have higher maximum values in the Ge-disl. sample, as evidenced by the enhanced ZLP intensity (Figure 3(a–c), (i)) and by the single bulk plasmon loss peaks; the effect is present in the double plasmon loss peaks, though it requires the subtraction of the background to be brought to evidence (*not shown here*). Furthermore, the Ge-disl. spectrum shows increased spectral weight and a modified lineshape in the 7–12 eV energy-loss region, with a lower relative contribution in the high-energy-loss tail.

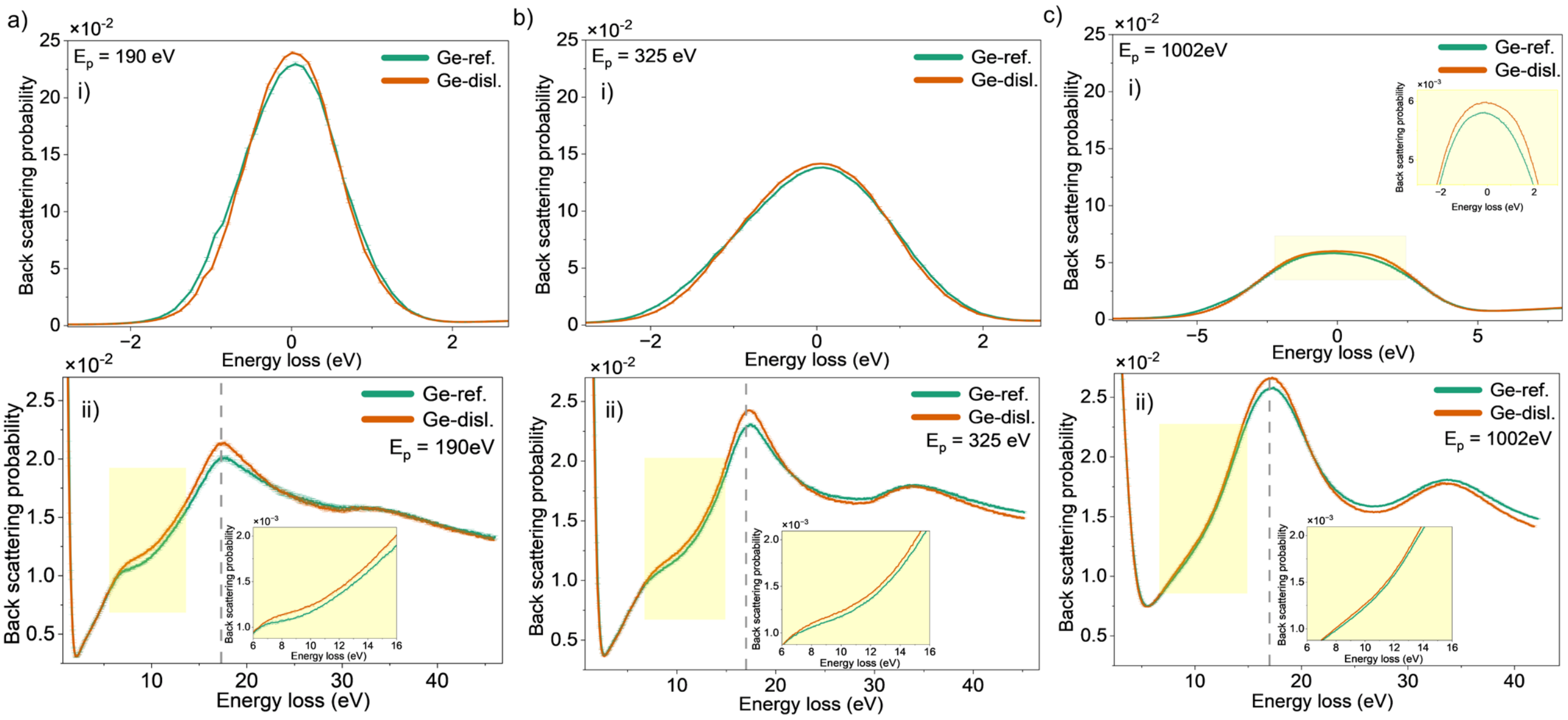

***Figure 3*** *Backscattering-probability spectra of the Ge-ref. and Ge-disl. samples acquired at PE energies of (a) 190 eV, (b) 325 eV, and (c) 1002 eV. Spectra are normalised to the integral of the intensity over the full energy range for each sample. Panel (i) shows the zero-loss peak (ZLP); panel (ii) shows the energy-loss region, and the insets zoom in on the 7-12 eV range. Each spectrum represents the average of five independent acquisitions from the sample surface.*

These observations suggest that the presence of dislocations redistributes the energy-dependent scattering probability of the detected backscattered-electron signal, enhancing elastic scattering (ZLP) and energy-specific inelastic excitations, such as interband/surface plasmon losses in the 7-12 eV range **[22–24]** and bulk plasmon losses in the 16-17 eV and 34 eV energy-loss regions **[25–27]**, while suppressing the contribution from the high-energy-loss background. Thus, more generally, dislocations appear to enhance well-defined scattering channels while reducing the relative contribution of broadly distributed, cascaded energy-loss processes as probed by LV-REELS.

### 3.2.3 Dislocations modified bulk plasmon loss

To reliably compare single bulk plasmon contributions, we subtracted a linear background from the LV-REELS spectra, normalised to the intensity integrated over the full energy-loss range (-5 to 45 eV). The resulting peaks are shown in Figure 4(a–e). Figure 4(a) shows that the plasmon-scattering probability monotonically decreases as the PE energy decreases. This trend can be explained by the shallower penetration depth and smaller sampling volumes at lower PE energies, which consequently reduce the probability of bulk-valence-plasmon excitation. The peak energy is the same for both samples at $E_{PE}$ = 190 eV and $E_{PE}$ = 325 eV, indicating a constant valence-electron density. The slight energy shift (0.3 eV) towards lower energy loss of the plasmon peak measured at $E_{PE}$ =1002 eV may be related to the larger depth probed by the beam and a decrease in the bulk plasmon energy deep in the Ge, although the deteriorated shape and resolution of the CMA’s spectral response at higher PE energies reduce the reliability of this finding. The background subtraction confirms that bulk-plasmon scattering is more probable in the Ge-disl sample than in the Ge-ref sample.

One tentative explanation for the enhanced bulk-plasmon scattering in the presence of dislocations may be linked to dislocation-induced changes in electron diffraction and channelling conditions, which also underlie the increased elastic backscattering. A similar effect has been reported for bulk-plasmon excitation in Si(111), where deviations of the incident electron beam from the Bragg condition were found to enhance bulk plasmon-loss excitation **[36]**. By analogy, dislocation-induced changes to local diffraction conditions within the crystal may also contribute to enhanced bulk-plasmon scattering in the Ge-disl. sample. An additional explanation might be that the BSE-yield enhancement in the Ge-disl. sample is strongest in single- and few-scattering contributions at low energy losses, such as elastic and plasmon scattering, and diminishes at higher energy losses. This would suggest that dislocation-induced effects are more pronounced within confined interaction volumes, where electrons retain much of their initial momentum direction, than during multiple scattering across larger volumes, where momentum is increasingly randomised. Further, dislocations, by acting as local dissipative or recombination centres, may reduce the probability that multiple-scattered electrons escape the surface. By reducing the contribution from the high-energy-loss region, dislocations suppress the relative spectral weight of multiple-scattering events, thereby shifting the normalised spectral weight towards single- and few-scattering events.

The lineshape of the bulk plasmon-loss peak is predominantly Lorentzian at $E_{PE}$ = 190eV and $E_{PE}$ = 325 eV, consistent with homogeneous broadening and a finite lifetime governed by mechanisms such as Landau damping and scattering effects **[29–31,37]**. At $E_{PE}$ = 1002eV, the single plasmon peak becomes more Gaussian-like because the analyser's absolute energy resolution decreases (~6 eV). Figure 4(b) compares the normalised plasmon loss spectra, showing a slight broadening of the plasmon-loss peak FWHM at $E_{PE}$ = 190eV compared with $E_{PE}$ = 325eV, despite higher instrumental energy resolution at lower PE energy. Symmetric broadening of bulk valence plasmonic resonance can be attributed to the surface-related decay channels **[38]**. In TEM-EELS analysis, this experimental broadening is evident as the probed specimens become thinner, and the surface effects become increasingly dominant **[38,39]**. In LV-REELS, lower PE energies bring shallower interaction volumes in the material, so that the contribution of the interface with the overlayer increases. We speculate that this may lead to spectral broadening of plasmonic peaks measured by REELS, as in EELS. In contrast to TEM-EELS, Cherenkov contributions can be ruled out because their energy-threshold conditions are not met under the present experimental LV-REELS conditions **[40,41]**. By inspection of Figure 4(b), it is worth noting that at all PE kinetic energies the FWHM of the plasmon peaks (~ 6 eV) exceeds the typical 3.1 eV-3.9 eV range reported by fully bulk-sensitive methods on single crystals **[29,31]**; neither can they be merely justified by convolution with the instrumental energy resolution at the lower PE kinetic energy (e.g. of ~1.36 eV at $E_{PE}$ = 190 eV). This finding is possibly the fingerprint of an increased contribution from surface-assisted loss mechanisms to the valence-plasmon features observed in LV-REELS, which is peculiar to its surface-sensitive nature, and could establish its uniqueness and complementarity to other microscopic techniques when performed in an SEM.

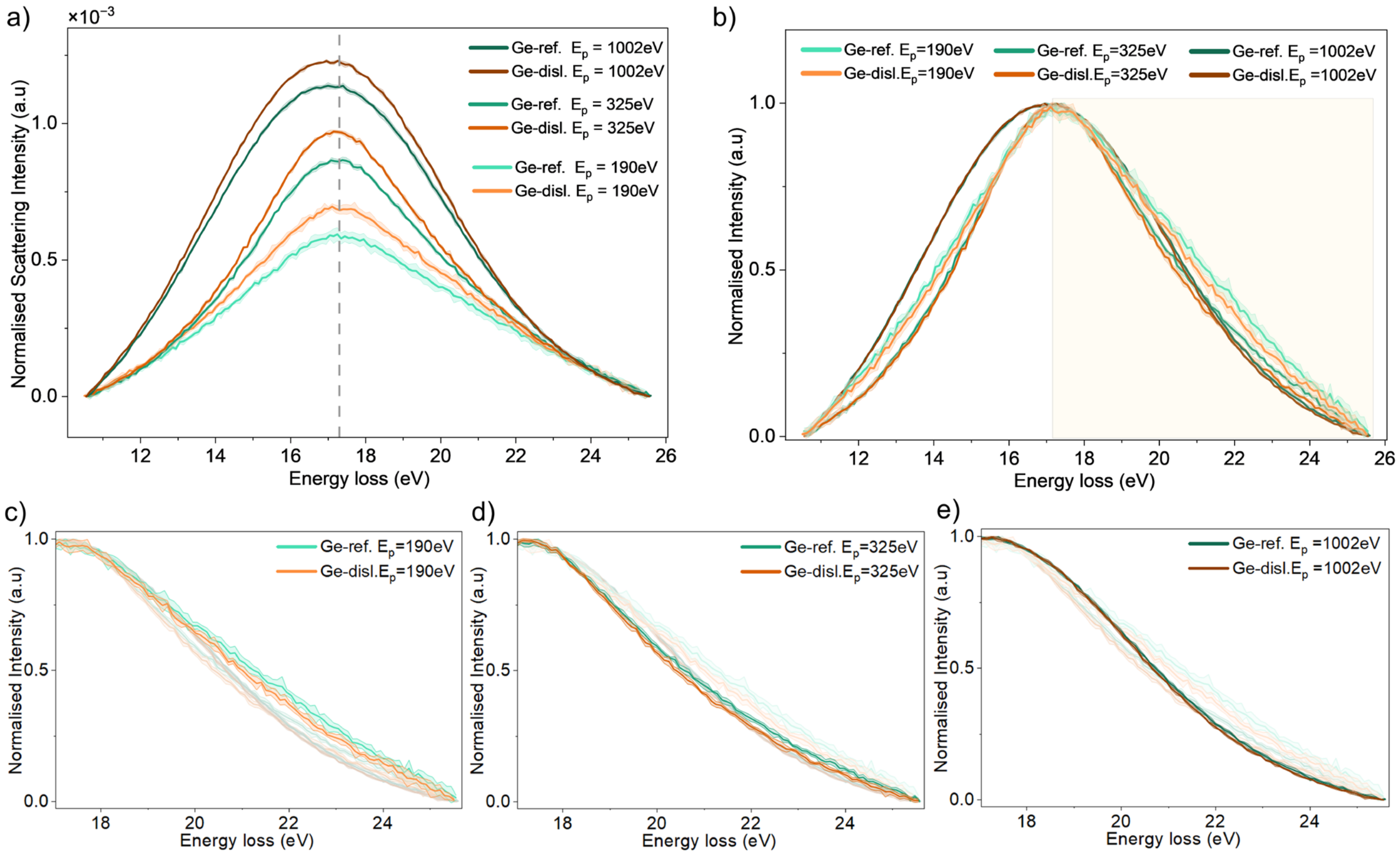

*Figure 4 (a) First bulk plasmon-loss peaks of the Ge-ref. and Ge-disl. samples measured at different Primary Electron (PE) energies after subtraction of a linear background from the normalised scattering probability spectra in Fig. 3. (b) Spectra in (a) after normalisation to the maximum. (c–e) Enlarged views of the high-energy loss tails of the normalised spectra shown in (b); in full colours, the spectra measured at PE energies of 190 eV in (c), 325 eV in (d), and 1002 eV in (e).*

Superimposed on the broadening, a consistent asymmetry appears on the high-energy-loss side, resulting in a narrower plasmon-loss peak for the Ge-disl sample than for the Ge-ref sample. This difference is statistically robust and more pronounced at lower primary-beam energies, due to higher absolute energy resolution of the CMA (Figure 4(c–e)). This asymmetric difference cannot be explained solely by a lifetime variation, which causes symmetric broadening; contributions from other mechanisms must also be investigated.

The simultaneous increase of the intensity in the 7-12 eV energy loss range (Fig. 3.a (ii)) and on the higher energy loss side of the single plasmon loss from 18 to 24 eV (Fig. 4.c) suggests the presence of one interband excitation/surface plasmon and two interband excitation/surface plasmon energy losses, centered at 11 eV and 22 eV, respectively. These losses increase their cross section at lower PE energy **[25,26]**, which may result from the longer interaction time of BSE electrons in the surface volume as their kinetic energy decreases ($E_{PE}$ = 190 eV versus $E_{PE}$ = 325 eV). Moreover, the intensity in those energy-loss ranges is greater in the Ge-disl sample than in the Ge-ref sample, supporting an enhancing role for the presence of dislocations. This effect, a key feature observed by LV-REELS, needs further investigation to clarify. We note that the interface with the (C+O) overlayer may play a role here, as suggested by the enhancement around 7.5 eV in LV-REELS at $E_{PE}$ = 80eV, promoted by surface oxidation of the Ge(111) surface **[27].**

### 3.2.4 Dislocation-specific losses

The raw LV-REELS spectra superimpose information related to the specimen's fundamental energy excitations, retained in the BSE subset that experiences a single inelastic scattering event, onto the background formed by BSE that undergo two or more inelastic scattering events. To isolate these energy-specific losses and then identify the ones that are fingerprints of dislocations, we used Tougaard’s QUASES-XS-REELS software to subtract the extrapolated multiple-scattering background from the LV-REELS spectra **[42]**. Tougaard background subtraction yields a single-scattering loss distribution that provides the energy-dependent probability density associated with individual inelastic scattering events. By normalising this distribution to its integrated intensity over the considered energy-loss range, we obtain the Normalised Single Scattering Probability (NSSP), which indicates the probability that a BSE undergoing a single inelastic scattering event will experience that specific energy loss. Figures 5a(i) and 5b(i) present the NSSP at $E_{PEs}$ of 190 and 325 eV, where the peaks are better resolved due to the CMA's better energy resolution. Single-scattering losses are enhanced (single interband transition/surface plasmon in the region from 7 to 12 eV, single bulk plasmon around 16-18 eV), while multiple-scattering events are depleted (double bulk plasmon around 34 eV). The single bulk-plasmon inelastic scattering probability is higher for Ge-disl. than for Ge-ref., while the tail at larger energy loss is lower, consistent with the observations discussed in Sections 3.2.2 and 3.2.3. We can identify these enhancements as fingerprints of dislocations in the Ge-disl sample.

The negative second derivative of the single-scattering probability spectra allows us to highlight the curvature of the spectra as a function of the energy loss, as shown in Fig. 5a(ii) and 5b(ii) at $E_{PE}$ =190 and $E_{PE}$ =325 eV, respectively. Below 10 eV, several distinct features emerge in both samples, with similar overall spectral profiles, that can be attributed to the superposition of interband transitions and single surface plasmon generation, consistent with previously published optical and electron-beam studies of the spectral energy-loss function (ELF) in Ge **[22–24,43]**. The relative intensities and positions of the measured spectral features are influenced by the shallow probing depth and reflection geometry of LV-REELS, which make it sensitive to contributions from both bulk and surface excitations. By comparing spectra of Ge-ref. and Ge-disl., changes in the relative branching ratios of the energy-loss channels are evident in Figure 5a,b(ii). Notably, the spectral line shape in the 7–12 eV region differs between the two samples. The negative second derivative reveals an underlying feature in the Ge-disl. sample that is absent in Ge-ref and is particularly pronounced at $E_{PE}$ =190 eV.

This line-shape modification is accompanied by increased spectral weight and integrated intensity, as shown in Figs. 2, 3, and 5. Thus, we identify two main energy-loss ranges: the first (7–12 eV) includes the interband transitions superimposed on surface plasmon generation, while the second involves bulk plasmon generation (16-17 eV), with dislocations affecting the energy-loss spectrum at the Ge(001) surface/interface. Previous theoretical and experimental EELS studies of dislocations in diamond have shown that modifications to the electronic structure at dislocation cores can influence the electron energy-loss response around ~5–10 eV **[44]**. Although, to the best of current knowledge, the corresponding effects of dislocations on the low-loss response of Ge have not been investigated, the shared diamond-cubic structure of Ge and diamond provides a rationale for considering a related mechanism. Furthermore, analysis of the negative second derivative in LV-REELS supports high sensitivity to dislocations at the Ge(001)/(C+O) interface in SEM, similar to that shown by broad-beam LV-REELS for surface oxidation of the Ge(111) surface in ref. **[27]**.

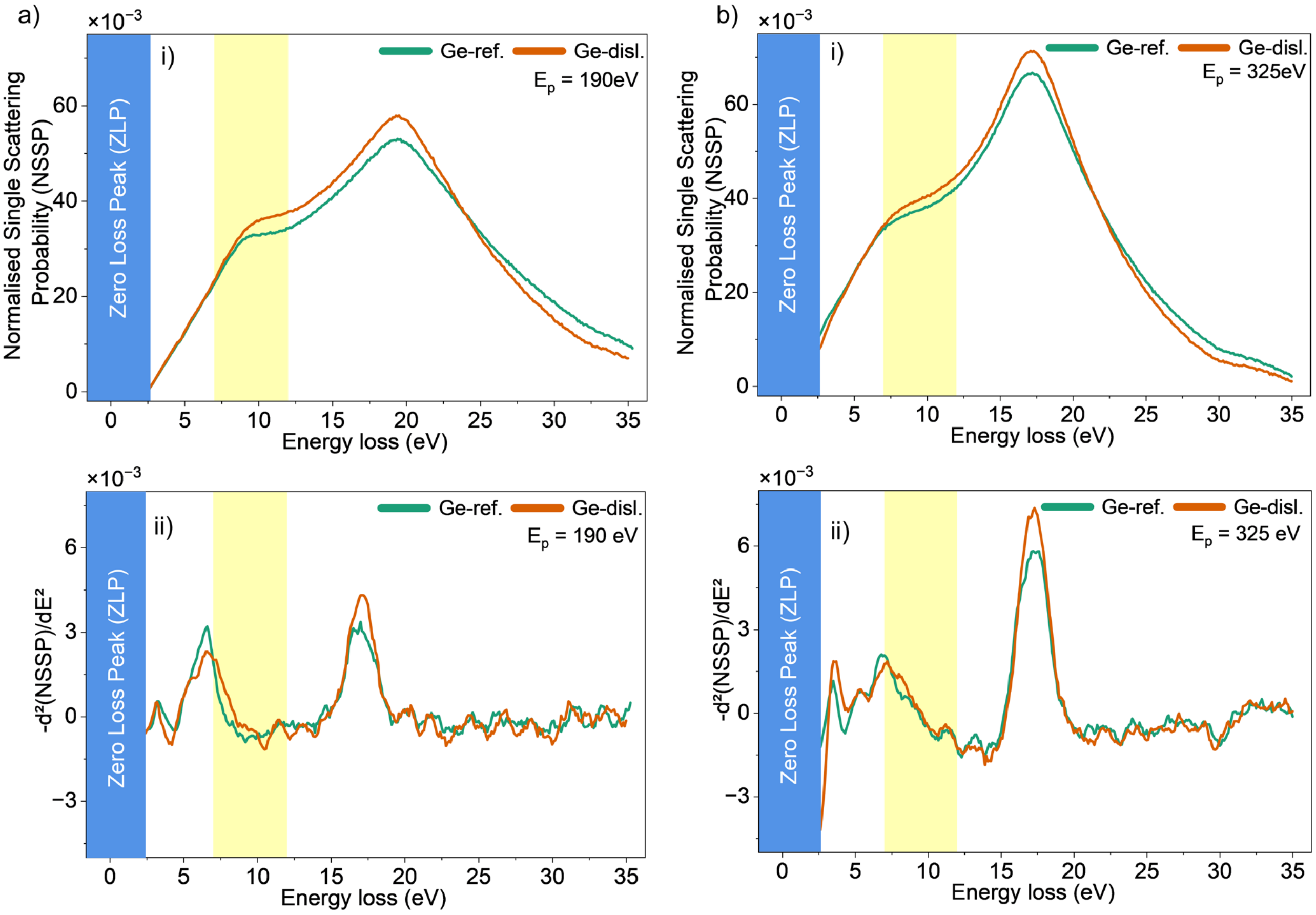

***Figure 5** Normalised single-electron scattering probabilities(NSSP) of Ge-ref. and Ge-disl. measured at PE energies of (a) 109 eV and (b) 325 eV, after Tougaard background subtraction. The lower plot presents the negative second derivative (−2DE) of NSSP, where a Savitzky–Golay filter (2,20) was applied, using an energy step of 0.1 eV, giving an effective energy resolution of 2 eV (in the lower panel only).*

Therefore, the enhanced spectral response in Ge-disl may reflect threading dislocations at the surface and in the subsurface region, which are absent in Ge-ref. Additionally, the LV-REELS reflection geometry provides a more spatially and angularly averaged dislocation response than the EELS study **[44]**. Collectively, these observations demonstrate LV-REELS sensitivity to defect-associated changes in the near-surface loss response of crystalline Ge and lay the foundation for investigating the mechanisms governing dislocation-related REELS contrast in Ge and other semiconductors.

## 4. Conclusions

This study demonstrates the potential of LV-REELS implemented in a UHV SEM as a surface-sensitive, non-destructive, spatially selective technique for detecting structural defects in crystalline semiconductors, with the possibility of electric *in operando* actuation. We present the first investigation of threading dislocations at the surface of Ge epilayers grown on a Si substrate employing LV-REELS. In the presence of dislocations, specific fingerprints are evident in the LV-REELS spectrum, such as enhanced total backscattering yield and scattering probability, mainly regarding the elastic peak and inelastic contributions from bulk plasmon excitation around 16-17 eV. Besides, a spectral fingerprint in Ge dislocated samples is observed in the low-loss region around 7-12 eV, which is particularly sensitive to the surface structure. The spectral contrast in elastic and plasmon scattering behaviour can be linked to modified electron-channelling effects in the presence of dislocations. Also, LV-REELS brings to evidence the peaks in the modified ELF of the dislocated Ge layer above 4 eV, a spectral region that remains challenging for conventional optical techniques.

These findings highlight two complementary opportunities: i) utilising ELF contrast in energy-loss-dependent BSE yield for rapid, high-throughput and surface-sensitive defect detection, and ii) investigating defect-induced modifications to energy-loss pathways associated with fundamental electronic excitations, also including defect-enabled loss channels. Detecting spectral features associated with defects is particularly significant, as defects themselves are considered functional elements in emerging quantum devices. The spatial selectivity achievable within the SEM platform will be particularly relevant for emerging devices in which defects are distributed heterogeneously across micro- and nanoscale regions **[45]**. Therefore, this work paves the way for a surface-sensitive complement to TEM-EELS, with comparatively straightforward specimen preparation. Overall, this work establishes an experimental foundation for REELS-based spectroscopy in SEMs and its application to broader challenges in semiconductor characterisation. Future research should aim at theoretical reinforcement of possible mechanisms underlying the LV-REELS contrast.

# Supplementary Material

## S1.1 Auger Electron Spectrum (AES) for surface composition

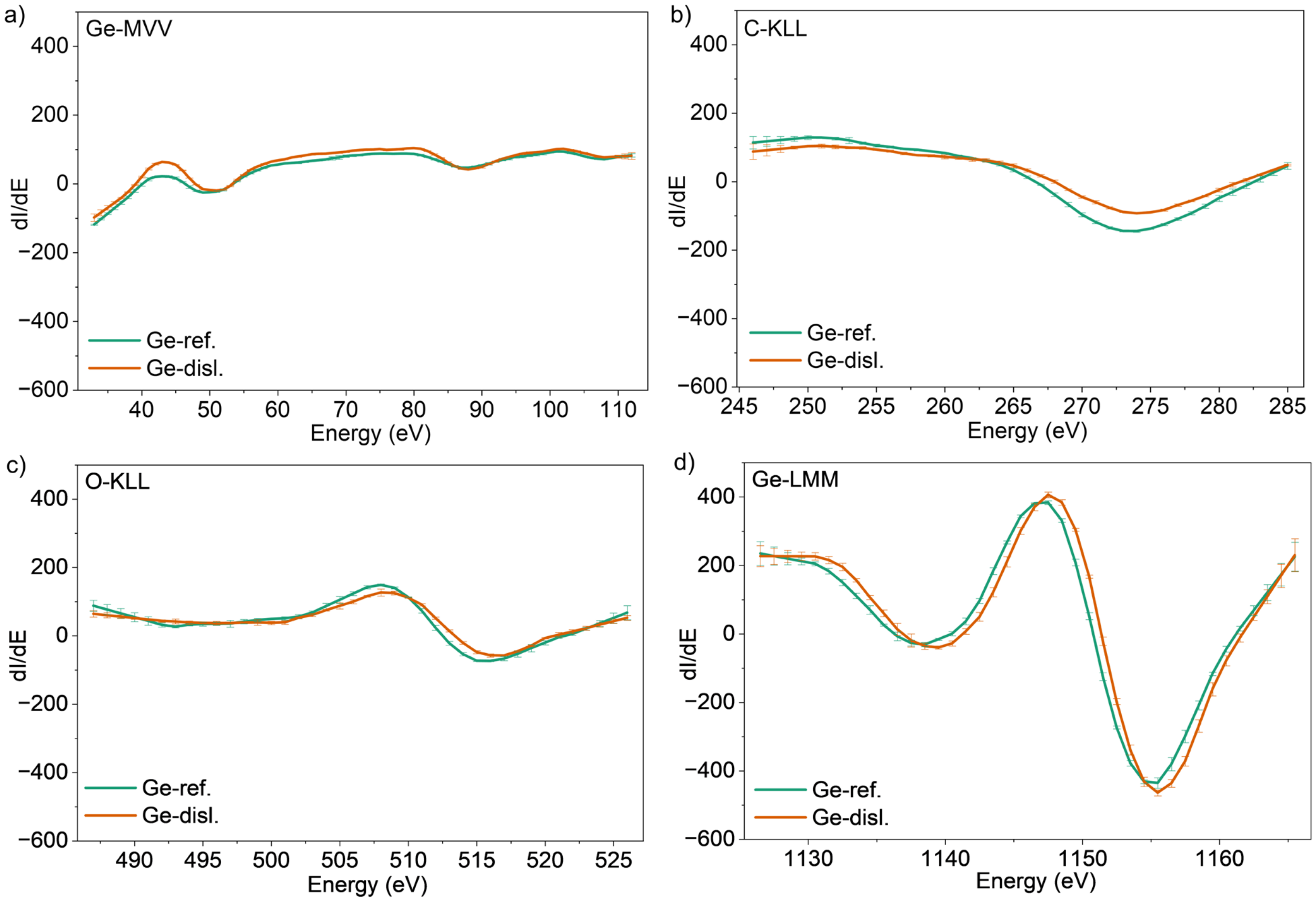

***Figure S1.*** *Raw Auger electron spectroscopy (AES) spectra showing the characteristic Auger transitions of : (a) Germanium (MVV~53 eV), (b)Carbon (KLL~272 eV), (c)Oxygen (KLL~510 eV), and (d)Germanium (LMM~1157 eV). The spectra were acquired at a PE energy of 3 keV and an electron beam current of ~12 nA, from an acquisition area of 23×18 µm.*

The spectra presented in Fig. S1(a–d) represent the raw Auger electron spectroscopy (AES) signals of a) Germanium (MVV~53 eV), b) Carbon (KLL~272 eV), c) Oxygen (KLL~510 eV), and d) Germanium (LMM~1157 eV). These Auger lines shown have not been corrected using the corresponding relative sensitivity factors (RSFs). For quantitative and comparative analysis, the measured Auger peak-to-peak intensities are further corrected using the appropriate RSF values (0.140 for Ge-MVV, 0.165 for C, 0.338 for O) for the respective elements and Auger transitions, as specified for the SAM at 3 keV PE energy. This comparison confirms that the presence of the contaminants (C, O) is relatively limited compared with Ge.

## S1.2. Estimation of composition and thickness of C+O overlayer using *in situ* Ar+ ion sputtering

Using Auger Electron spectro-microscopy and the relative sensitivity factors (RSFs) of 0.165 for C and 0.338 for O at a primary electron (PE) energy of 3 keV, we determined the relative sensitivity-corrected atomic ratio of the overlayer composition to be C/O = 2.5 for the Ge-ref sample. The atomic ratios relative to Ge were Ge:O:C = 1:0.11:0.28 for the Ge-ref sample and 1:0.09:0.19 for the Ge-disl. sample. The effective attenuation lengths (EALs) of the Ge MVV (~53 eV) and LMM (~1157 eV) Auger electrons traversing this overlayer were then estimated using the NIST EAL database**[19]**; as shown in Table S1, considering the experimental geometry shown in Fig. 1a (main text).

We modelled the (C+O) overlayer as uniform and homogeneous, using an estimated density of 1.9 g $cm^{-3}$ and a bandgap of 1.6 eV. We adopted the latter as an approximation based on the value reported for monolithic graphene oxide **[46]**.

***Table S1**. Calculated EAL and IMFP using the NIST database for the electrons at respective energies, passing through a C+O overlayer in the Ge-ref. sample.*

| Auger line Ge (eV) | EAL (Å) | IMFP (Å) |
| --- | --- | --- |
| 53 | ~ 3.4 | ~ 6.135 |
| 1157 | ~ 29.112 | ~ 30.62 |

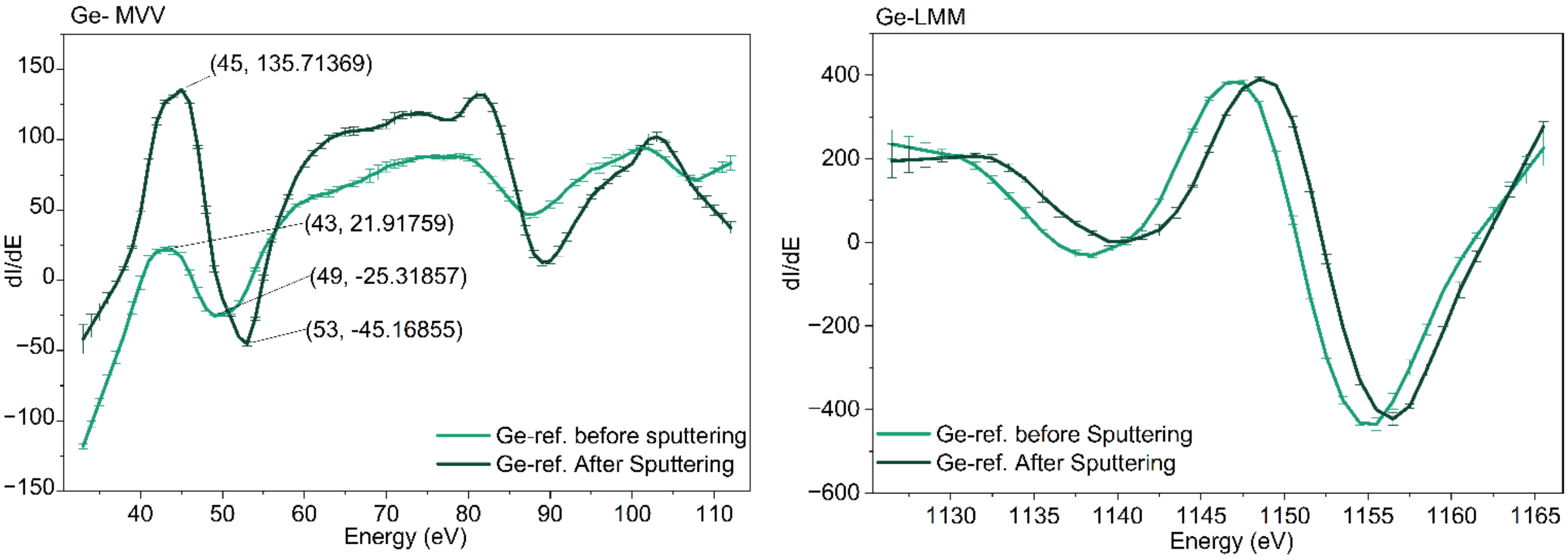

***Figure S2**.Comparison of the attenuation of the Ge Auger lines, (a) MVV (~53 eV) and (b) LMM (~1157 eV), before and after $Ar^{+}$ ion sputtering. The comparison is shown for the Ge-ref sample, which exhibited a more heavily contaminated surface layer than the Ge-disl sample. Sputtering was performed at 0.7 keV for 15 min using an $Ar^{+}$ ion beam current of 170–190 nA and a raster area of 1 × 1 $mm^2$. The first-derivative spectra represent the average of three AES acquisitions acquired over a 23 × 18 $μm^2$ area using a 3 keV*

*primary-electron beam (~12 nA). A Savitzky–Golay filter (2, 8) was applied, with an acquisition energy step of 1 eV. The spectrum was acquired over 3 different surface areas and then averaged.*

The Ge MVV (~53 eV) and LMM (~1157 eV) Auger signals were acquired before and after in situ Ar+ ion surface sputtering to assess attenuation of their intensities by the surface (C+O) overlayer. As shown in Fig. S2a and b, respectively, sputtering did not affect the Ge LMM intensity but increased the Ge MVV intensity by a factor of 3.83. Furthermore, the spectral features observed between 80 and 113 eV are also attributed to Ge Auger emission, with no characteristic Si Auger features detected around 96 eV. This indicates that surface Si is not detectable in the HF-etched Ge disl. sample, both before and after Ar-ion sputtering.

From the variations in the intensity (I) of the Ge MVV line at 53eV, the thickness of the (C+O) composite overlayer can be calculated as follows:

$$I = I_0 \exp\left(-\frac{t}{EAL}\right) \implies t = EAL \ \ln\frac{I_0}{I} \quad (1)$$

Here "$t$" is the thickness of the overlayer.

Using the EAL value for the Auger line at 53 eV (table S1), the estimated overlayer thickness for the Ge-ref. and Ge-disl. samples would be,

$$t_{Ge\text{-}ref} = 4.5 \ Å$$

$$t_{Ge\text{-}disl.} = 2.21 \ Å$$

***Table S2** Calculated EAL and IMFP using the NIST database for electrons at the respective primary electron energies used in LV-REELS, passing through a C+O overlayer.*

| Energy (eV) | EAL (Å) | IMFP (Å) |
| --- | --- | --- |
| 190 | ~ 7 | ~ 8.88 |
| 325 | ~ 10.46 | ~ 12.17 |
| 1000 | ~ 25.85 | ~ 27.37 |

The calculated EALs at the electron energies used for LV-REELS are reported in Table S2. Because these values exceed the estimated thickness of the (C + O) overlayer, the signal from the underlying Ge film contributes reliably to the LV-REELS spectra. It is worth noting that this system of (C+O) overlayer is the most conservative approximation, also due to the lower electron beam dose ($\frac{1}{740}$) used in the LV-REELS in comparison with AES acquisition.

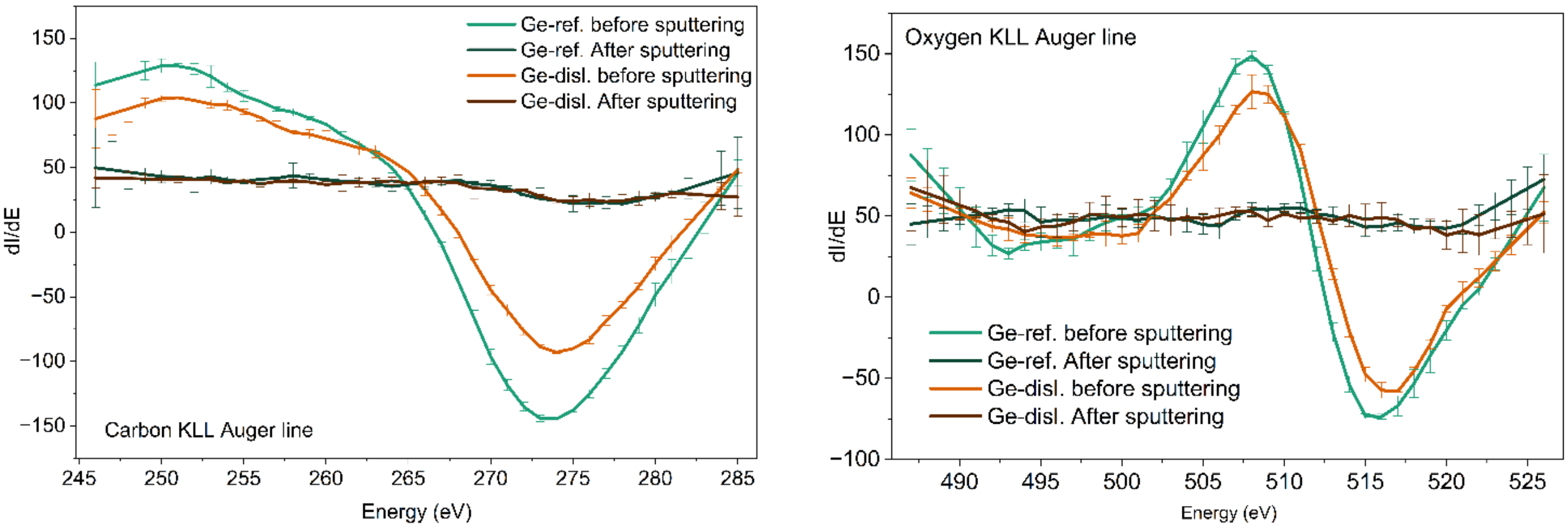

***Figure S3*** *Carbon (left) and Oxygen (right) Auger lines before and after Ar+ ion sputtering*

As shown in Fig. S3, the Auger electron signals of carbon and oxygen decrease to negligible levels following $Ar^+$ ion sputtering. Despite using the same electron dose for post-sputtering AES acquisition, the carbon signal remains negligible, suggesting that carbon contamination during UHV-AES and REELS measurements originates primarily from the migration and electron-induced dissociation of pre-adsorbed hydrocarbons, rather than from the chamber walls. The concurrent reduction in carbon and oxygen signals further indicates that these species are surface adsorbates rather than intrinsic constituents of the Ge sample.

# S1.3. ZLP Intensity contrast beyond the surface contamination layer

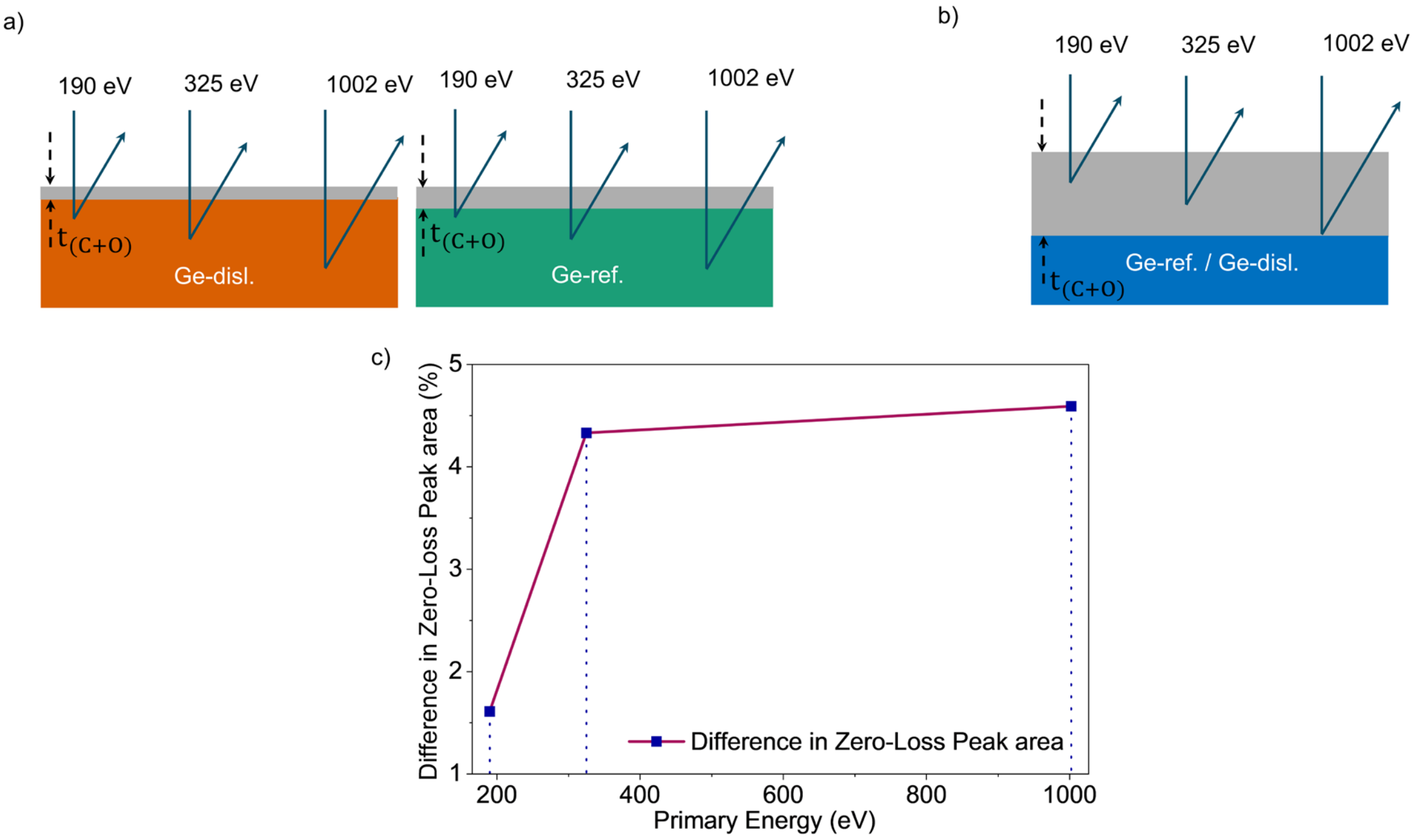

***Figure S4** (a) Schematic of elastic single-electron backscattering from Ge-ref. and Ge-disl. samples with a continuous, semi-transparent (C+O) overlayer at different primary energies (PEs). (b) Corresponding schematic for an opaque, thick overlayer. (c) Percentage difference in the zero-loss peak (ZLP) area between Ge-disl. and Ge-ref. samples, normalised by the sum of their ZLP areas, as a function of PE.*

As shown in Figure S3(b), the limiting case is one in which the primary electrons interact predominantly with the C(+O) overlayer, with negligible contribution from the underlying Ge. In this scenario, the ZLP contrast would be governed by the overlayer properties and would show little/no dependence on PE if the overlayer completely suppressed the Ge contribution at all investigated energies. However, an exclusively overlayer-confined interaction is inconsistent with the experimental evidence. The Ge Auger line at approximately 53 eV indicates observation of Ge beneath the overlayer; also, the bulk plasmon excitations in the LV-REELS spectra at all investigated PE values further confirm interaction with the Ge bulk.

The difference in ZLP area between Ge-disl. and Ge-ref. increases from approximately 1.6% at 190 eV to 4.3% at 325 eV and 4.6% at 1002 eV as shown in Figure S3c. This increasing trend contradicts the decrease expected if the contrast were predominantly due to differences in the thickness of continuous overlayers.

Discontinuous contamination layers could, in principle, produce a nearly constant relative intensity difference if sufficiently thick contamination islands completely suppressed the ZL-BSE contribution from the underlying Ge at all investigated energies. In that limiting case, the contrast would primarily reflect differences in surface coverage rather than island thickness. However, maintaining such suppression even at 1002 eV would require contamination islands several nanometres thick. This seems unlikely, given the expected growth behaviour of surface contamination and the lack of corresponding morphological features in the SEM images.

Thus, neither attenuation by continuous overlayers nor complete suppression of the Ge signal by discontinuous contamination islands adequately explains the observed increase in ZLP contrast with PE. Instead, the PE dependence of contrast in ZLP strongly supports a contribution from the underlying Ge and indicates that the contrast predominantly arises from intrinsic differences in the elastic scattering properties of the Ge-disl. and Ge-ref. samples.

## References

[1] L. Reimer, Scanning Electron Microscopy: Physics of Image Formation and Microanalysis, Second Edition, Meas. Sci. Technol. 11 (2000) 1826. https://doi.org/10.1088/0957-0233/11/12/703.

[2] S. Zaefferer, N.-N. Elhami, Theory and application of electron channelling contrast imaging under controlled diffraction conditions, Acta Mater. 75 (2014) 20–50. https://doi.org/10.1016/j.actamat.2014.04.018.

[3] K. Mukherjee, B.A. Wacaser, S.W. Bedell, D.K. Sadana, Rapid imaging of misfit dislocations in SiGe/Si in cross-section and through oxide layers using electron channeling contrast, Appl. Phys. Lett. 110 (2017) 232101. https://doi.org/10.1063/1.4984210.

[4] X. Chen, D. Zuo, S. Kim, J. Mabon, M. Sardela, J. Wen, J.-M. Zuo, Large Area and Depth-Profiling Dislocation Imaging and Strain Analysis in Si/SiGe/Si Heterostructures, Microsc. Microanal. 20 (2014) 1521–1527. https://doi.org/10.1017/S1431927614012963.

[5] Y.A. Bioud, A. Boucherif, M. Myronov, A. Soltani, G. Patriarche, N. Braidy, M. Jellite, D. Drouin, R. Arès, Uprooting defects to enable high-performance III–V optoelectronic devices on silicon, Nat. Commun. 10 (2019) 4322. https://doi.org/10.1038/s41467-019-12353-9.

[6] L. Zeng, E. Olsson, Control of electrically and optically active structural disorder in 2D transition metal dichalcogenides, Npj 2D Mater. Appl. 10 (2026) 8. https://doi.org/10.1038/s41699-025-00645-2.

[7] B.L. French, S.W. King, Detection of surface electronic defect states in low and high-k dielectrics using reflection electron energy loss spectroscopy, J. Mater. Res. 28 (2013) 2771–2784. https://doi.org/10.1557/jmr.2013.274.

[8] M. Vos, S.W. King, B.L. French, Measurement of the band gap by reflection electron energy loss spectroscopy, J. Electron Spectrosc. Relat. Phenom. 212 (2016) 74–80. https://doi.org/10.1016/j.elspec.2016.08.001.

[9] J. Hwang, I.-Y. Park, T. Ogawa, A Cylindrical Lens Spectrometer with Parallel Detection for Reflection Electron Energy Loss Spectroscopy, Microsc. Microanal. 31 (2025) ozae118. https://doi.org/10.1093/mam/ozae118.

[10] F. Yubero, S. Tougaard, Quantitative analysis of reflection electron energy-loss spectra, Surf. Interface Anal. 19 (1992) 269–273. https://doi.org/10.1002/sia.740190152.

[11] J.W. Simonaitis, J.A. Alongi, B. Slayton, W.P. Putnam, K.K. Berggren, P.D. Keathley, Electron energy loss spectroscopy of two-dimensional materials in a scanning electron microscope, Phys. Rev. B 112 (2025) 235421. https://doi.org/10.1103/tdfh-1ppp.

[12] P.S. Goley, M.K. Hudait, Germanium Based Field-Effect Transistors: Challenges and Opportunities, Materials 7 (2014) 2301–2339. https://doi.org/10.3390/ma7032301.

[13] C. Rosenblad, H.R. Deller, A. Dommann, T. Meyer, P. Schroeter, H. von Känel, Silicon epitaxy by low-energy plasma enhanced chemical vapor deposition, J. Vac. Sci. Technol. A 16 (1998) 2785–2790. https://doi.org/10.1116/1.581422.

[14] D.R. Spalding, Electron microscopy evidence of plasmon-dislocation interactions, Philos. Mag. A J. Theor. Exp. Appl. Phys. 34 (1976) 1073–1082. https://doi.org/10.1080/00318087608227729.

[15] Y.-H. Li, B. Han, X.-L. Yang, R.-L. Mao, F.-C. Liu, R.-C. Shi, R.-S. Qi, X.-R. Hao, N. Li, B.-Y. Liu, X.-M. Li, J.-L. Du, J. Chen, W. Li, P. Gao, Single-Dislocation Phonons: Atomic-Scale Measurement and Their Thermal Properties, Chin. Phys. Lett. 42 (2025) 066302. https://doi.org/10.1088/0256-307X/42/6/066302.

[16] S. Marchionna, A. Virtuani, M. Acciarri, G. Isella, H. von Kaenel, Defect imaging of SiGe strain relaxed buffers grown by LEPECVD, Mater. Sci. Semicond. Process. 9 (2006) 802–805. https://doi.org/10.1016/j.mssp.2006.09.003.

[17] M. Halbwax, M. Rouviere, Y. Zheng, D. Debarre, L.H. Nguyen, J.-L. Cercus, C. Clerc, V. Yam, S. Laval, E. Cassan, D. Bouchier, UHV-CVD growth and annealing of thin fully relaxed Ge films on (0 0 1)Si, Opt. Mater. 27 (2005) 822–826. https://doi.org/10.1016/j.optmat.2004.08.005.

[18] R. Egerton, Physical Principles of Electron Microscopy: An Introduction to TEM, SEM, and AEM, Springer Science & Business Media, 2011.

[19] C.J. Powell, A. Jablonski, The NIST Electron Effective-Attenuation-Length Database, J. Surf. Anal. 9 (2002) 322–325. https://doi.org/10.1384/jsa.9.322.

[20] G.M. Vanacore, Quantitative investigation of the influence of carbon surfactant on Ge surface diffusion and island nucleation on Si(100), Phys. Rev. B 82 (2010). https://doi.org/10.1103/PhysRevB.82.125456.

[21] G. Vanacore, M. Zani, M. Bollani, D. Colombo, G. Isella, J. Osmond, R. Sordan, A. Tagliaferri, Size Evolution of Ordered SiGe Islands Grown by Surface Thermal Diffusion on Pit-Patterned Si(100) Surface, Nanoscale Res. Lett. 5 (2010) 1921. https://doi.org/10.1007/s11671-010-9781-0.

[22] R. Ludeke, A. Koma, Low-energy-electron-loss spectroscopy of Ge surfaces, Phys. Rev. B 13 (1976) 739–749. https://doi.org/10.1103/PhysRevB.13.739.

[23] P.D. Nguyen, D.M. Kepaptsoglou, R. Erni, Q.M. Ramasse, A. Olsen, Quantum confinement of volume plasmons and interband transitions in germanium nanocrystals, Phys. Rev. B 86 (2012) 245316. https://doi.org/10.1103/PhysRevB.86.245316.

[24] L.H.G. Tizei, M.R. Fiorentin, T. Dursap, T.M. Van Den Berg, M. Túnica, M. Palummo, M. Kociak, L. Vincent, M. Amato, Optical Absorption in Hexagonal-Diamond Si and Ge Nanowires: Insights from STEM-EELS Experiments and *Ab Initio* Theory, Nano Lett. 25 (2025) 8604–8611. https://doi.org/10.1021/acs.nanolett.5c01406.

[25] C.J. Powell, The Origin of the Characteristic Electron Energy Losses in Ten Elements, Proc. Phys. Soc. 76 (1960) 593. https://doi.org/10.1088/0370-1328/76/5/301.

[26] J. Thirlwell, The characteristic energy losses of slow electrons reflected from aluminium, germanium, copper and gold, Proc. Phys. Soc. 91 (1967) 552. https://doi.org/10.1088/0370-1328/91/3/305.

[27] J. von Wienskowski, H. Froitzheim, Oxidation of clean cleaved Ge (111) surfaces, Phys. Status Solidi B 94 (1979) 429–435. https://doi.org/10.1002/pssb.2220940213.

[28] L.H. Yang, K. Tőkési, J. Tóth, B. Da, H.M. Li, Z.J. Ding, Optical properties of silicon and germanium determined by high-precision analysis of reflection electron energy loss spectroscopy spectra, Phys. Rev. B 100 (2019) 245209. https://doi.org/10.1103/PhysRevB.100.245209.

[29] H.-J. Hinz, H. Raether, Line shape of the volume plasmons of silicon and germanium, Thin Solid Films 58 (1979) 281–284. https://doi.org/10.1016/0040-6090(79)90249-9.

[30] F. Caruso, Phonon-assisted damping of plasmons in three- and two-dimensional metals, Phys. Rev. B 97 (2018). https://doi.org/10.1103/PhysRevB.97.205118.

[31] K. Sturm, Local-Field Effects in the Plasmon Line Shape of Semiconductors of the Diamond and Zinc-Blende Structures, Phys. Rev. Lett. 40 (1978) 1599–1602. https://doi.org/10.1103/PhysRevLett.40.1599.

[32] X. Llovet, C.J. Powell, F. Salvat, A. Jablonski, Cross Sections for Inner-Shell Ionization by Electron Impact, J. Phys. Chem. Ref. Data 43 (2014). https://doi.org/10.1063/1.4832851.

[33] D. Drouin, A.R. Couture, D. Joly, X. Tastet, V. Aimez, R. Gauvin, CASINO V2.42—A Fast and Easy-to-use Modeling Tool for Scanning Electron Microscopy and Microanalysis Users, Scanning 29 (2007) 92–101. https://doi.org/10.1002/sca.20000.

[34] D.C. Joy, S. Luo, An empirical stopping power relationship for low-energy electrons, Scanning 11 (1989) 176–180. https://doi.org/10.1002/sca.4950110404.

[35] T.E. Everhart, Simple Theory Concerning the Reflection of Electrons from Solids, J. Appl. Phys. 31 (1960) 1483–1490. https://doi.org/10.1063/1.1735868.

[36] Y. Horio, H. Nakahara, J. Yuhara, Y. Takakuwa, Correlation between Plasmon Excitations and Wavefields under Reflection High-Energy Electron Diffraction Condition, E-J. Surf. Sci. Nanotechnol. 20 (2022) 76–84. https://doi.org/10.1380/ejssnt.2022-013.

[37] H.R. Philipp, H. Ehrenreich, Optical Properties of Semiconductors, Phys Rev 129 (1963) 1550–1560. https://doi.org/10.1103/PhysRev.129.1550.

[38] M.K. Kundmann, Study of Semiconductor Valence Plasmon Lineshapes via Electron Energy-Loss Spectroscopy in the Transmission Electron Microscope., PhD Thesis, University of California, Berkeley, 1988.

[39] Y.-C. Yang, L. Serafini, N. Gauquelin, J. Verbeeck, J.R. Jinschek, Improving the accuracy of temperature measurement on TEM samples using plasmon energy expansion thermometry (PEET): Addressing sample thickness effects, Ultramicroscopy 270 (2025) 114102. https://doi.org/10.1016/j.ultramic.2025.114102.

[40] L. Gu, Band-gap measurements of direct and indirect semiconductors using monochromated electrons, Phys. Rev. B 75 (2007). https://doi.org/10.1103/PhysRevB.75.195214.

[41] H.R. Philipp, Optical Constants of Germanium in the Region 1 to 10 ev, Phys. Rev. 113 (1959) 1002–1005. https://doi.org/10.1103/PhysRev.113.1002.

[42] S. Tougaard, I. Chorkendorff, Differential inelastic electron scattering cross sections from experimental reflection electron-energy-loss spectra: Application to background removal in electron spectroscopy, Phys. Rev. B 35 (1987) 6570–6577. https://doi.org/10.1103/PhysRevB.35.6570.

[43] R. Joshi, N. Hong, N. Singh, M. Mahdi, M.K. Hudait, Optical constants and critical-point transitions in biaxially tensile-strained epitaxial thin films of germanium, Phys. Rev. Appl. 23 (2025) 024037. https://doi.org/10.1103/PhysRevApplied.23.024037.

[44] C.J. Fall, A.T. Blumenau, R. Jones, P.R. Briddon, T. Frauenheim, A. Gutiérrez-Sosa, U. Bangert, A. E. Mora, J.W. Steeds, J.E. Butler, Dislocations in diamond: Electron energy-loss spectroscopy, Phys. Rev. B 65 (2002) 205206. https://doi.org/10.1103/PhysRevB.65.205206.

[45] V. Mondiali, M. Bollani, D. Chrastina, R. Rubert, G. Chahine, M.I. Richard, S. Cecchi, L. Gagliano, E. Bonera, T. Schülli, L. Miglio, Strain release management in SiGe/Si films by substrate patterning, Appl. Phys. Lett. 105 (2014) 242103. https://doi.org/10.1063/1.4904455.

[46] J.H. Chu, J. Kwak, S.-D. Kim, M.J. Lee, J.J. Kim, S.-D. Park, J.-K. Choi, G.H. Ryu, K. Park, S.Y. Kim, J.H. Kim, Z. Lee, Y.-W. Kim, S.-Y. Kwon, Monolithic graphene oxide sheets with controllable composition, Nat. Commun. 5 (2014) 3383. https://doi.org/10.1038/ncomms4383.